\documentclass[aps,prx,10pt,twocolumn,nofootinbib,longbibliography,amsmath,amssymb]{revtex4-2}
\usepackage[T1]{fontenc}
\usepackage[utf8]{inputenc}
\usepackage{lmodern}
\usepackage{amsthm,mathtools,bm}
\usepackage{braket,microtype}
\usepackage{tikz}
\usepackage[]{hyperref}
\hypersetup{
    colorlinks,
    linkcolor={red},
    citecolor={blue},
    urlcolor={blue}
}
\hypersetup{pdftitle={Conditional Scale Invariance of a Haar-Random Quantum State},
 pdfauthor={Sangchul Oh},
 pdfkeywords={Haar measure, random quantum states, conditional states, scale invariance,
 random tensor networks, Page formula, quantum benchmarking}}
\newtheorem{theorem}{Theorem}[section]

\newtheorem{corollary}[theorem]{Corollary}
\newtheorem{proposition}[theorem]{Proposition}
\theoremstyle{remark}

\newcommand{\E}{\mathbb{E}}
\newcommand{\Haar}{\mathrm{Haar}}
\newcommand{\Dir}{\mathrm{Dir}}
\DeclareMathOperator{\Tr}{Tr}

\begin{document}
\title{Conditional Scale Invariance of a Haar-Random Quantum State}
\author{Sangchul Oh}
\email{sangchul.oh@siu.edu}
\affiliation{Department of Physics, Southern Illinois University Carbondale, IL 62901}
\date{\today}

\begin{abstract}
We prove that the post-measurement state of a Haar-random pure state is itself Haar-random on the reduced 
Hilbert space, independently of the subsystem measurement outcome. This quantum-state-level conditional 
scale invariance lifts the Born probability result of [Oh, arXiv:2602.19448] to the amplitude level, 
retaining phase information inaccessible to probability distributions alone. From this theorem, we derive 
three structural consequences. First, sequential conditioning defines a binary tree in which the states 
at each fixed depth are mutually independent Haar-random vectors.  A single Haar-random state thus gives 
rise to a tree tensor network with independent branching probabilities and independent one-qubit leaf 
vectors. Second, the rescaled squared Schmidt coefficients of the conditional states obey 
the Marchenko--Pastur law in the limit of large subsystem dimensions at fixed aspect ratio. Third, 
the mean entanglement entropy within each conditional state obeys Page's formula at the remaining 
dimensions. These results suggest a renormalization-group interpretation in which conditioning preserves 
the form of the Haar measure as the system size
decreases.
\end{abstract}
\maketitle

\section{Introduction}
A Haar-random quantum state $\ket{\psi}$ on $n$ qubits is the quantum analog of a point chosen uniformly on 
a high-dimensional sphere. Such states play a central role in quantum chaos~\cite{HaakeChaos}, 
random matrix theory~\cite{MehtaRMT,CollinsNechitaRMT}, black hole information~\cite{PageBlackHole,HaydenPreskill}, 
and random circuit sampling as a proposed test of quantum advantage~\cite{Boixo,Arute}. Small subsystems 
of a Haar-random pure state are typically nearly maximally 
mixed~\cite{Lubkin,Page}, and the mean entanglement entropy of a bipartition satisfies Page's
formula~\cite{Page,FoongKanno}. For $N=2^n$, the probability vector $\bigl(p(x)\bigr)_{x\in\{0,1\}^n}$ 
follows the flat Dirichlet distribution $\Dir(1,\ldots,1)$ on the $(N-1)$-dimensional 
simplex~\cite{DirichletOriginal,ZyczkowskiSommers}. For a fixed bit string $x$, the Born probability 
$p(x)=|\braket{x|\psi}|^2$ has the $\mathrm{Beta}(1,N-1)$ distribution. As $N\to\infty$, the rescaled
probability $Np(x)$ approaches an exponential distribution with unit mean.

Our previous work~\cite{OhScale} showed the conditional scale invariance of the Dirichlet structure of 
a Haar-random quantum state. For any bipartition $\mathcal H=\mathcal H_A\otimes\mathcal H_B$, 
the conditional probability vector $\bigl(p(y\mid b)\bigr)_{y\in\{0,1\}^{|A|}}$
obtained by measuring $B$ and observing outcome $b$ follows the same flat Dirichlet law, now with 
$2^{|A|}$ components. This property follows from the symmetry and neutrality of the Dirichlet
distribution~\cite{ConnorMosimann} and the independence of gamma proportions from their sum~\cite{Lukacs}.
The frozen-tree sampler~\cite{OhFrozenTree} exploits this property to draw a bit string
from a fixed realization of the probability distribution in $O(n)$ time per sample.

A natural question is whether conditional scale invariance extends from Dirichlet probability 
distributions to quantum states. Here, we prove that \emph{the conditional state $\ket{\psi_{A\mid b}}$ 
of a Haar-random pure state $\ket{\psi}$ is itself Haar-random on the Hilbert space of $A$, 
independently of the measurement outcome $b$ on $B$.} This is strictly stronger than 
the probability-level result of our previous work~\cite{OhScale}. The conditional state predicts 
the statistics of any subsequent measurement on $A$, including interference between amplitudes that have 
the same moduli but different phases. A Haar-random conditional state $\ket{\psi_{A|b}}$ implies 
the flat Dirichlet distribution $(p(y|b))_y$ for subsystem $A$ but carries additional phase information 
invisible to probability distributions. We explore the consequences for the conditioning tree and for 
scale-invariant entanglement.

\section{Conditional State of a Haar-Random Quantum State}

\paragraph*{Haar-random quantum state}
Let $\mathcal H_n=(\mathbb C^2)^{\otimes n}$ be the Hilbert space of
$n$ qubits, with dimension $N=2^n$. The Haar measure $\Haar(\mathbb C^N)$
is the unique unitarily invariant probability measure on the unit
sphere $S^{2N-1}\subset\mathbb C^N$~\cite{Wootters1990}. A Haar-random
state $\ket{\psi}\sim\Haar(\mathbb C^N)$ can be written as
\begin{equation}
 \ket{\psi}=\sum_{i=0}^{N-1} c_i\ket{i},\qquad
 c_i=\frac{z_i}{\sqrt{\sum_{j=0}^{N-1}|z_j|^2}},
 \label{eq:gaussrep}
\end{equation}
where the $z_i\sim {\cal CN}(0,1)$ are independent, identically distributed standard
complex normal random variables~\cite{CollinsNechitaRMT,Nechita}.

\paragraph*{Conditional quantum state}
Consider a system of $n$ qubits partitioned into subsystems $A$ and $B$ of $n_A$ and $n_B$ qubits, 
respectively, with $n=n_A+n_B$.  The total Hilbert space is $\mathcal H_A\otimes\mathcal H_B$, 
where $M=\dim\mathcal H_A=2^{n_A}$, $K=\dim\mathcal H_B=2^{n_B}$, and $N=MK$. A general pure state 
of the composite system can be expanded as
\begin{equation}
 \ket{\psi}=\sum_{y,b}\psi_{y,b}\,\ket{y}_A\ket{b}_B,
 \label{eq:bipartition}
\end{equation}
where $y\in\{0,1\}^{n_A}$ and $b\in\{0,1\}^{n_B}$. If $B$ is measured in a fixed orthonormal basis 
$\{\ket{b}_B\}$ and the outcome is $b$, the post-measurement state is
\begin{equation}
 \ket{\psi_{A\mid b}}\otimes\ket{b}_B .
\end{equation}
Here the conditional state of subsystem $A$ is
\begin{equation}
 \ket{\psi_{A\mid b}}=\frac{(I_A\otimes\bra{b}_B)\ket{\psi}}{\sqrt{p(b)}}
 =\sum_y\frac{\psi_{y,b}}{\sqrt{p(b)}}\ket{y}_A,
 \label{eq:conditionalstate}
\end{equation}
where $p(b)=\sum_y|\psi_{y,b}|^2>0$ is the marginal probability of the observed outcome. 
The conditional bit-string probability is $p(y\mid b)=|\psi_{y,b}|^2/p(b)$. If we discard 
the outcome, the state on $A$ is the reduced density operator
\begin{equation}
 \rho_A=\Tr_B(\ket{\psi}\bra{\psi})
 =\sum_b p(b)\ket{\psi_{A\mid b}}\bra{\psi_{A\mid b}} .
 \label{eq:rhoA}
\end{equation}
The conditional states together with their Born weights form the projected ensemble~\cite{CotlerProjected}.
A conditional state of $A$ is pure even when $\rho_A$ is highly mixed. For example, measuring one qubit 
of the Bell state $(\ket{00}+\ket{11})/\sqrt{2}$ in the computational basis leaves the other qubit in 
$\ket{0}$ or $\ket{1}$ according to the record. An observer without that record assigns the state $I/2$.

\begin{theorem}[Conditional Scale Invariance]\label{thm:csi}
Consider a Haar-random state $\ket{\psi}\sim \Haar(\mathbb{C}^N)$ on 
$\mathcal{H}=\mathcal{H}_A\otimes \mathcal{H}_B$
with $M=2^{n_A}$, $K=2^{n_B}$, $N=MK$, and $n=n_A + n_B$. For every $b\in\{0,1\}^{n_B}$ with $p(b)>0$,
the post-measurement state after measuring subsystem $B$ is Haar-random
\begin{equation}
\ket{\psi_{A\mid b}}\sim \Haar(\mathbb{C}^M).
\label{eq:theorem1}
\end{equation}
Moreover, for distinct $b\ne b'$, the conditional states $\ket{\psi_{A\mid b}}$ and $\ket{\psi_{A\mid b'}}$
are mutually independent.
\end{theorem}

\begin{proof}
For fixed $b$, define the unnormalized Gaussian slice $\bm z_b=\sum_y z_{y,b}\ket{y}_A$, where 
$z_{y,b}$ are the independent variables of Eq.~\eqref{eq:gaussrep} in the chosen product basis.
Write $\bm z$ for the full Gaussian vector, so $\|\bm z\|^2=\sum_b\|\bm z_b\|^2$. The amplitude 
slice $\bm v_b=(I_A\otimes\bra{b}_B)\ket{\psi}$ then satisfies
\begin{equation}
 \bm v_b=\frac{\bm z_b}{\|\bm z\|},\qquad
 \bm z_b\sim\mathcal{CN}(0,I_M).
 \label{eq:sliceGaussian}
\end{equation}
Since $p(b)=\|\bm z_b\|^2/\|\bm z\|^2$, the common normalization cancels in 
Eq.~\eqref{eq:conditionalstate}. Thus $\ket{\psi_{A\mid b}}=\bm z_b/\|\bm z_b\|$ almost surely. 
The isotropy of $\bm z_b$ makes its direction uniform on $S^{2M-1}$~\cite{Meckes}. Distinct slices 
contain disjoint sets of independent Gaussian variables. Normalizing each slice by its own length 
therefore gives mutually independent directions.
\end{proof}

Thus, after measuring $B$ and obtaining $b$, the state of $A$ is again Haar-random at 
the reduced dimension,
\begin{equation}
 \ket{\psi}\sim\Haar(\mathbb C^{MK})
 \quad\Longrightarrow\quad
 \ket{\psi_{A\mid b}}\sim\Haar(\mathbb C^M).
 \label{eq:scale}
\end{equation}
The randomness in Eq.~\eqref{eq:scale} is over the input wave functions. For repeated preparations 
of a particular $\ket{\psi}$, the same outcome $b$ always gives the same conditional state.

Theorem~\ref{thm:csi} implies the flat Dirichlet law for $\bigl(p(y\mid b)\bigr)_y$ by Born's 
rule~\cite{OhScale}. The converse fails. For a pure state, the probabilities fix the moduli 
$\sqrt{p(y\mid b)p(y'\mid b)}$ of the off-diagonal density matrix elements but leave their phases 
undetermined. For instance, $(\ket{0}\pm\ket{1})/\sqrt{2}$ give identical probabilities in the
computational basis and opposite outcomes in a Pauli $X$ measurement.

\section{Conditional Scale Invariance}\label{sec:csi}

\subsection{Quantum-state analog of Lukacs’s theorem}
Lukacs' theorem~\cite{Lukacs} characterizes the gamma distribution
through the independence of a proportion and a sum. For independent,
nondegenerate positive variables $X_1$ and $X_2$, the ratio
$X_1/(X_1+X_2)$ is independent of $X_1+X_2$ if and only if both
variables are gamma-distributed with a common scale parameter.
For $k$ independent gamma variables with a common scale, the
normalized vector $(X_1/S,\ldots,X_k/S)$, with $S=\sum_i X_i$, is
Dirichlet-distributed and independent of $S$. At the probability
level, this property gives the independence of the conditional
distributions $\bigl(p(y\mid b)\bigr)_y$ from the marginal probabilities
$p(b)$~\cite{OhScale,Lukacs}. The corresponding amplitude-level
statement concerns the entire direction of each complex vector.
\begin{theorem}[Quantum Lukacs Theorem]\label{lem:alukacs}
Under the assumptions of Theorem~\ref{thm:csi}, the conditional
states $\{\ket{\psi_{A\mid b}}\}_b$ are mutually independent, each
distributed according to $\Haar(\mathbb C^M)$. The entire family is
independent of the marginal probability vector
$\bm p=(p(b))_b\sim\Dir(M,\ldots,M)$. In particular,
$\ket{\psi_{A\mid b}}$ is independent of $p(b)$ for every fixed $b$.
\end{theorem}

\begin{proof}
By Eqs.~\eqref{eq:gaussrep} and~\eqref{eq:sliceGaussian}, the
unnormalized slices $\bm z_b$ are independent isotropic complex Gaussian
vectors. For each $b$, the spherical decomposition of $\bm z_b$ separates
its direction $\ket{\psi_{A\mid b}}=\bm z_b/\|\bm z_b\|$ from its squared
length $R_b=\|\bm z_b\|^2$~\cite{Meckes}. The direction is Haar-random
and independent of $R_b$. Each $R_b$ is the sum of $M$ independent
exponential variables of unit mean, so $R_b\sim\mathrm{Gamma}(M,1)$
in the shape--scale convention.

Since the slices are independent, the joint distribution of the
pairs $(\ket{\psi_{A\mid b}},R_b)$ factors over $b$. Each factor
in turn separates into a Haar measure and a gamma density. Grouping
all Haar factors together proves that the whole family of directions
is independent of the whole family of squared lengths.

Finally, the marginal probabilities are
\begin{equation}
 p(b)=\sum_y|\psi_{y,b}|^2=\frac{R_b}{\sum_{b'}R_{b'}}.
 \label{eq:weights}
\end{equation}
Because $\bm p$ is a function of the $R_b$ alone, it is independent
of all the conditional states. Normalizing these independent gamma
variables gives $\bm p\sim\Dir(M,\ldots,M)$.
\end{proof}

Theorem~\ref{lem:alukacs} is the quantum-state analog of the
probability-level independence in Ref.~\cite{OhScale}. It also explains why Born weighting
preserves the Haar law. A local unitary on $A$ rotates the direction
of each slice while leaving all $p(b)$ unchanged. Even an unusually
probable outcome therefore selects no preferred direction. Explicitly, for any bounded function $f$
of the conditional state, the ensemble average conditioned on
detecting $b$ is
$\E[p(b)f(\psi_{A\mid b})]/\E[p(b)]=\E[f(\psi_{A\mid b})]$.
The probabilities themselves remain correlated by $\sum_b p(b)=1$.


\subsection{Conditional-state decomposition of the joint state}
At conditioning level $\ell = |B|$ (with $M = 2^{n-\ell}$ and $K = 2^\ell$), the Haar-random state $\ket{\psi}$
can be decomposed in terms of the conditional states of subsystem $A$ as
\begin{equation}
\ket{\psi}
= \sum_{b\in\{0,1\}^\ell}
\sqrt{p(b)}\,\ket{\psi_{A\mid b}}\otimes\ket{b}_B.
\label{eq:evaporationstate}
\end{equation}
This is a coherent decomposition of the original state before
measurement. The phases of the vectors in Eq.~\eqref{eq:evaporationstate}
are inherited from Eq.~\eqref{eq:conditionalstate}. A phase common
to all amplitudes of one branch is unobservable within that branch,
yet it contributes to interference between branches. This decomposition
differs from the Schmidt decomposition because the mutually independent
Haar-random states $\{\ket{\psi_{A\mid b}}\}_b$ are generally nonorthogonal.

\begin{corollary}[Structure of the joint state]\label{cor:joint_structure}
Let $\rho_A^{(\ell)} = \Tr_B(\ket{\psi}\!\bra{\psi})$ and $\rho_B^{(\ell)} = \Tr_A(\ket{\psi}\!\bra{\psi})$ be the reduced density operators of Eq.~\eqref{eq:evaporationstate}.
They have the following properties.
\begin{enumerate}
\item The reduced state of $A$ is a random mixture of $K$ mutually independent Haar-random pure states,
\begin{equation}
\rho_A^{(\ell)}
= \sum_b p(b)\ket{\psi_{A\mid b}}\!\bra{\psi_{A\mid b}},
\end{equation}
where $\bm{p}=(p(b))_b \sim \Dir(M,\ldots,M)$ is independent of $\{\ket{\psi_{A\mid b}}\}_b$.

\item The reduced state of $B$ has matrix elements
\begin{equation}
\bra{b}\rho_B^{(\ell)}\ket{b'}
= \sqrt{p(b)p(b')}\,
\braket{\psi_{A\mid b'}|\psi_{A\mid b}},
\label{eq:rhoB}
\end{equation}
with marginal probabilities $p(b)$ on the diagonal and conditional-state overlaps off the diagonal.

\item Since $\ket{\psi}$ is pure, the two subsystems have equal entanglement entropy,
\begin{equation}
S(\rho_A^{(\ell)}) = S(\rho_B^{(\ell)}).
\end{equation}
\end{enumerate}
\end{corollary}

\begin{proof}
Taking the partial traces of Eq.~\eqref{eq:evaporationstate} over
$B$ and $A$ gives $\rho_A^{(\ell)}$ and $\rho_B^{(\ell)}$,
respectively. The distribution of $\bm p$ and its independence
from the conditional states follow from Theorem~\ref{lem:alukacs}.
The two reduced states of a pure state have the same nonzero
eigenvalues and hence equal entropies.
\end{proof}

For $b\ne b'$, fix $\ket{\psi_{A\mid b'}}$ and choose it as the
first vector of a basis on $A$. By independence, $\ket{\psi_{A\mid b}}$
is Haar-random in this basis. Its $M$ squared components have equal
means and sum to one. Hence
\begin{equation}
 \E\!\left[|\braket{\psi_{A\mid b'}|\psi_{A\mid b}}|^2\right]=\frac1M .
 \label{eq:overlap}
\end{equation}
Thus a given pair of distinct branches becomes nearly orthogonal
for large $M$. If $K>M$, the entire family cannot be orthogonal.

Equation~\eqref{eq:rhoB} has a direct physical interpretation. For
a single qubit $B$, the mean of a Pauli $X_B$ measurement on the
original state is $\langle X_B\rangle=2\operatorname{Re}\bra{0}\rho_B^{(1)}\ket{1}$.
The overlap of the two conditional states therefore controls
interference on $B$. Measuring $B$ in the computational basis and
discarding the outcome removes this coherence while leaving
$\rho_A^{(1)}$ unchanged.

\section{The Conditioning Tree}\label{sec:tree}

\subsection{Recursive conditioning}
Iterating conditional scale invariance across sequential single-qubit measurements generates a hierarchy of
Haar-random states at progressively smaller scales.

\begin{theorem}[Conditioning Tree]\label{thm:tree}
Let $\ket{\psi}$ be a Haar-random state of $n$ qubits. Measure $k$ distinct qubits $Q_1,\ldots,Q_k$ in 
the computational basis, in any fixed order, with $1\le k<n$. For each record $b=(b_1,\ldots,b_k)$, 
the conditional state on the remaining subsystem $A$ satisfies
\begin{equation}
\ket{\psi_{A\mid b}} \sim \Haar(\mathbb{C}^{2^{n-k}}),
\label{eq:conditioningtree}
\end{equation}
with the same law for all outcome strings $b$ and all fixed measurement orders. Moreover, the $2^k$ 
conditional states $\{\ket{\psi_{A\mid b}}\}_{b\in\{0,1\}^k}$ are mutually independent and jointly 
independent of the outcome probabilities $\bm{p}=(p(b))_b$.
\end{theorem}

\begin{proof}
We proceed by induction on $k$. The case $k=1$ follows from Theorem~\ref{thm:csi}. After the first $k-1$ 
projections, the induction hypothesis gives a Haar-random state on $A\cup\{Q_k\}$ of dimension $2^{n-k+1}$. 
Applying Theorem~\ref{thm:csi} to the measurement of $Q_k$ gives Eq.~\eqref{eq:conditioningtree}.

Projectors on distinct qubits commute. For fixed outcomes on each qubit, the order of projection therefore 
leaves the final vector unchanged. Permutation invariance of the Haar measure also makes its law independent 
of which $k$ qubits are measured.  Treating these qubits as one subsystem, Theorem~\ref{lem:alukacs}
gives both independence statements.
\end{proof}

Each experimental run follows one sequence of outcomes. The tree describes all possible records for 
the same initial wave function. Repeated preparations allow one to explore different branches.

\subsection{Tree structure and emergent random tensor network}

For an $n$-qubit Haar-random state $\ket{\psi}$, recursive single-qubit conditioning generates 
a complete binary tree of depth $n-1$. Let $u=b_{1:\ell}=(b_1,\ldots,b_\ell)$ be a record at depth $\ell$,
$A_\ell$ the set of remaining qubits, and $\ket{\psi_u}=\ket{\psi_{A_\ell\mid u}}$. The empty record is
denoted by $\emptyset$.
\begin{itemize}
\item \emph{Root (depth $0$).} The initial state is
$\ket{\psi_\emptyset}=\ket{\psi}\sim\Haar(\mathbb C^{2^n})$.
\item \emph{Depth $\ell$ ($0\le\ell\le n-1$).} The $2^\ell$ nodes carry
mutually independent states $\ket{\psi_u}\sim\Haar(\mathbb C^{2^{n-\ell}})$.
\item \emph{Leaves (depth $n-1$).} The $2^{n-1}$ Haar-random
qubit vectors give uniform points on the Bloch sphere, each with
a uniform overall phase.
\end{itemize}

At an internal node $u$, let $u0$ and $u1$ denote the two extended records. Placing the next measured qubit 
$Q_{\ell+1}$ last in the tensor product, we have
\begin{align}
\ket{\psi_u} = \sqrt{q_u}\,\ket{\psi_{u0}}\otimes\ket{0} + \sqrt{1-q_u}\,\ket{\psi_{u1}}\otimes\ket{1},
\label{eq:transitionmap}
\end{align}
where $q_u=p(u0)/p(u)$ is the probability of outcome zero given $u$, with $p(\emptyset)=1$. 
Both child states are independent Haar vectors in dimension $M_1=2^{n-\ell-1}$. Each is 
a normalized projection of the parent. Thus states at a common depth are independent, whereas 
a parent determines its descendants. 
\begin{proposition}[Emergent tree tensor network]\label{prop:rtn}
The conditioning tree factorizes one $n$-qubit Haar-random
state into two independent families of variables.
\begin{enumerate}
\item The $2^{n-1}$ leaf vectors $\ket{\psi_u}$, $|u|=n-1$, are mutually independent and distributed 
according to $\Haar(\mathbb C^2)$.  
\item The $2^{n-1}-1$ internal branching probabilities are mutually independent over all nodes and 
depths. At depth $\ell$, $q_u\sim\mathrm{Beta}(2^{n-\ell-1},2^{n-\ell-1})$ for $0\le\ell\le n-2$.
\end{enumerate}
Conversely, contracting Eq.~\eqref{eq:transitionmap} from the leaves
to the root, with the phases of the leaf vectors retained, reproduces
$\ket{\psi}$ exactly.
\end{proposition}

\begin{proof}
In the Gaussian representation, the $2^{n-1}$ leaf slices $\bm z_u$ are independent 
$\mathcal{CN}(0,I_2)$ vectors. By spherical decomposition their directions 
$\ket{\psi_u}=\bm z_u/\|\bm z_u\|$ are mutually independent and jointly independent of the squared
lengths $R_u=\|\bm z_u\|^2\sim\mathrm{Gamma}(2,1)$.

At an internal node $u$ of depth $\ell$, the two child subtrees use disjoint Gaussian variables. 
Their squared lengths $R_{u0}$ and $R_{u1}$ are independent $\mathrm{Gamma}(M_1,1)$ variables.
Hence $R_u=R_{u0}+R_{u1}\sim\mathrm{Gamma}(2M_1,1)$, and 
$q_u=R_{u0}/R_u\sim\mathrm{Beta}(M_1,M_1)$ is independent of $R_u$~\cite{Lukacs}.

For the induction, suppose that within each child subtree the splits are mutually independent 
and independent of that child's squared length. This holds trivially at a leaf. Independence of
the two subtrees makes all their splits jointly independent of $(R_{u0},R_{u1})$, hence of 
$(q_u,R_u)$. Since $q_u$ is independent of $R_u$, the assertion carries over to the parent. 
Continuing to the root proves mutual independence of all splits. They depend only on the leaf 
lengths and are therefore independent of the leaf vectors. Dividing
$\bm z_u=\bm z_{u0}\otimes\ket{0}+\bm z_{u1}\otimes\ket{1}$
by $\sqrt{R_u}$ gives Eq.~\eqref{eq:transitionmap}.
\end{proof}

\begin{figure}[tb]
\centering
\includegraphics[width=0.48\textwidth]{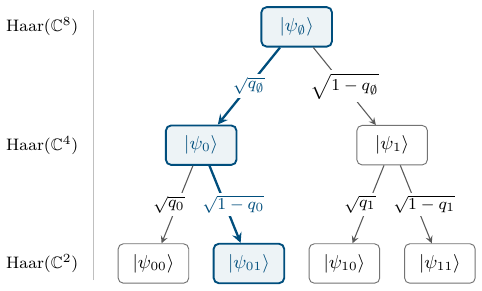}
\caption{Three-qubit conditioning tree. Left and right edges give the amplitude factors for outcomes 
$0$ and $1$ in Eq.~\eqref{eq:transitionmap}. Each row consists of independent Haar vectors. 
The highlighted path has probability $p(01)=q_\emptyset(1-q_0)$.}
\label{fig:tree}
\end{figure}

The wavefunction tree is a quantum generalization of the frozen-tree construction introduced in 
Ref.~\cite{OhFrozenTree}. While the frozen tree encodes the hierarchical structure of
Born probabilities, the wavefunction tree extends this structure to complex amplitudes, preserving 
the relative phases necessary for quantum interference and the exact reconstruction of the original 
quantum state. The frozen tree is recovered by applying Born's rule at each level, including the final 
measurement of the one-qubit leaf states.

In Fig.~\ref{fig:tree}, record $01$ selects $\ket{\psi_{01}}$. In the original state this leaf 
contributes the amplitude vector $\sqrt{q_\emptyset(1-q_0)}\ket{\psi_{01}}$. Its phase relative 
to $\ket{\psi_{00}}$ is measurable. After outcome $0$ on $Q_1$, a Pauli $X$ measurement on $Q_2$ 
gives, by Eq.~\eqref{eq:rhoB},
\begin{equation}
 \langle X_{Q_2}\rangle_{b_1=0}
 =2\sqrt{q_0(1-q_0)}\,
 \operatorname{Re}\braket{\psi_{00}|\psi_{01}} .
\end{equation}
Applying $Z$ to $Q_2$ before this measurement changes the sign of $\ket{\psi_{01}}$ relative to 
$\ket{\psi_{00}}$ and reverses the signal. All computational-basis probabilities and all four
leaf Bloch vectors remain unchanged.

At each internal node, form the $M_1\times2$ matrix $V_u$ whose columns are the two normalized 
child vectors. Its Gram matrix has unit diagonal and off-diagonal entry 
$\braket{\psi_{u0}|\psi_{u1}}$. By Eq.~\eqref{eq:overlap}, the mean squared modulus of this entry
is $1/M_1$. Hence $V_u^\dagger V_u$ approaches $I_2$ in probability as $M_1$ grows. Near 
the leaves, overlaps can remain appreciable.  In the random tensor network of Hayden 
\textit{et al.}~\cite{HaydenRTN}, one assigns independent random tensors to the vertices. In
Proposition~\ref{prop:rtn}, the independent branching probabilities and leaf vectors emerge by 
resolving a single Haar-random state.

\section{Entanglement as an RG Fixed Point}\label{sec:ent}

Consider a tripartition of the $n$ qubits into $A \cup B \cup C$, where subsystem $C$ (of $\ell$ qubits) is 
measured in the computational basis with outcome $c_{1:\ell}\in\{0,1\}^\ell$. Physically, projective 
measurements on a large fraction of a many-body system often disentangle the remaining degrees of freedom. 
For a Haar-random state, however, quantum information is scrambled uniformly across all subsystems: after 
observing $c$, the post-measurement state $\ket{\psi_{AB\mid c}}$ on $A\cup B$ is pure, 
yet $A$ and $B$ remain generically volume-law entangled. Below we show that both the average entanglement 
entropy and the full entanglement spectrum across $A|B$ are invariant under conditioning.

\subsection{Page formula at every scale}

\begin{theorem}[Scale-Invariant Entanglement]\label{thm:ent}
Let $\ket{\psi}\sim \Haar(\mathbb{C}^{2^n})$, fix a conditioning level $\ell = |C| \in \{0,\ldots,n-2\}$, 
and consider any bipartition $A | B$ of the remaining $n-\ell$ qubits with $|A| \le |B|$. Then the average 
von Neumann entropy (in nats) of $\rho_{A\mid c} 
= \Tr_{B}\bigl(\ket{\psi_{AB\mid c}}\!\bra{\psi_{AB\mid c}}\bigr)$ is
\begin{equation}
\E\bigl[S(\rho_{A\mid c})\bigr] 
= \sum_{k=2^{|B|}+1}^{2^{|A|+|B|}} \frac{1}{k} - \frac{2^{|A|}-1}{2\cdot 2^{|B|}}.
\label{eq:pageformula}
\end{equation}
This expression depends only on $|A|$ and $|B|$, and is independent of the conditioning level $\ell$ and 
the outcomes $c$.
\end{theorem}

\begin{proof}
For $\ell>0$, Theorem~\ref{thm:tree} gives
$\ket{\psi_{AB\mid c}}\sim\Haar(\mathbb C^{mr})$ with $m=2^{|A|}$ and for every $c$.
For $\ell=0$ this is the initial Haar state. Applying Page's
formula~\cite{Page,FoongKanno} to the cut $A\mid B$ yields
Eq.~\eqref{eq:pageformula}, with $S(\rho)=-\Tr(\rho\ln\rho)$.
\end{proof}

Equation~\eqref{eq:pageformula} implies that the entanglement of the post-measurement state follows 
the exact Page curve of an unmeasured $(n-\ell)$-qubit random state: regardless of how many qubits 
$\ell$ have been projected out or which outcome string $c$ occurred, no entanglement signature 
of the prior measurements remains in the statistical law of $A\cup B$.

\begin{corollary}[Near-maximal entanglement at every scale]\label{cor:nearmax}
For $m \ll r$ with $m=2^{|A|}$ and $r= 2^{|B|}$, expansion of the harmonic sum in
Eq.~\eqref{eq:pageformula} gives
\begin{equation}
 \E\bigl[S(\rho_{A\mid c})\bigr]
 =\ln m-\frac{m^2-1}{2mr}+O(r^{-2}).
 \label{eq:nearmax}
\end{equation}
The maximal entropy is $\ln m=|A|\ln 2$. For $1\ll m\ll r$, the leading deficit is 
$m/(2r)=2^{-(|B|-|A|)-1}$, exponentially small in the difference in qubit numbers.
\end{corollary}

For $r\gg m$, the unmeasured complement $B$ acts as an effective infinite-temperature bath for $A$. 
Indeed, the mean purity $\E\Tr\rho_{A\mid c}^2=(m+r)/(mr+1)$~\cite{Lubkin} and Cauchy--Schwarz 
give $\E\|\rho_{A\mid c}-I_m/m\|_1\le\sqrt{(m^2-1)/(mr+1)}$. Thus local measurements on $A$ typically 
see a nearly maximally mixed state even though $AB$ is pure.

\subsection{RG fixed-point interpretation}

Theorem~\ref{thm:ent} admits a renormalization-group (RG)
interpretation. Tracing out $C$ generally leaves $AB$ in a mixed
state. Conditioning on the outcome $c$ acts as a \emph{pure-state
decimation} from $n$ to $n-\ell$ qubits. With measurement operator
$K_c=I_{AB}\otimes\bra{c}_C$ and $p(c)=\|K_c\ket{\psi}\|^2>0$,
the normalized map is
\begin{equation}
 \mathrm{RG}_{\ell,c}\bigl(\ket{\psi}\bigr)
 \equiv \frac{K_c\ket{\psi}}{\sqrt{p(c)}}
 =\ket{\psi_{AB\mid c}} .
 \label{eq:decimation}
\end{equation}
Let $\ket{\Psi_j}$ denote a Haar-random state of $j$ qubits.
By Theorems~\ref{thm:csi} and~\ref{lem:alukacs}, for every record
$c\in\{0,1\}^{\ell}$,
\begin{equation}
 \mathrm{RG}_{\ell,c}\bigl(\ket{\psi_n}\bigr)
 \overset{\mathrm{d}}{=}\ket{\psi_{n-\ell}} .
 \label{eq:rgfixed}
\end{equation}
Here $\overset{\mathrm{d}}{=}$ denotes equality in distribution.
In this sense the family of Haar measures is an RG fixed point.
At fixed $m$ and $r$, the entire entanglement spectrum, and hence
all R\'enyi entropies, have the same distribution as for a Haar
state prepared directly on $AB$. The entropy of a given subsystem
can still change when another qubit is measured.

This behavior contrasts sharply with other standard state families. Product states form a trivial 
zero-entanglement fixed point under single-qubit conditioning. For stabilizer states, the nonzero
eigenvalues of a reduced state are equal and the entanglement entropy is an integer multiple of 
$\ln 2$~\cite{Gottesman,Fattal}. A local Pauli measurement on a Bell pair, for example, reduces
its entanglement entropy from $\ln 2$ to zero. The Haar ensemble instead realizes a maximally 
scrambled fixed point at which volume-law entanglement is self-similar across scales.

\subsection{Marchenko--Pastur as a scale-invariant distribution}
While the von Neumann entropy summarizes entanglement in a single number, the full bipartite 
entanglement structure—including all R\'enyi entropies—is encoded in the \emph{entanglement spectrum}.
The eigenvalues $\lambda_i$ of $\rho_{A\mid c}$ are the squared Schmidt coefficients 
of $\ket{\psi_{AB\mid c}}$. Reshaping the Gaussian slice for $c$ into an $m\times r$ matrix $G$ gives
$\rho_{A\mid c}=GG^\dagger/\Tr(GG^\dagger)$, a normalized Wishart
matrix~\cite{ZyczkowskiSommers,Nechita}. This representation is exact at finite $m$ and $r$.
Since $\sum_i\lambda_i=1$, the mean eigenvalue is $1/m$. In the limit $m,r\to\infty$ with $m/r\to\gamma\in(0,1]$,
the empirical distribution of $x_i=m\lambda_i$ converges to the
Marchenko--Pastur (MP) law~\cite{MarchenkoPastur,Nechita}
\begin{align}
 \rho_{\mathrm{MP}}(x)
 &=\frac{\sqrt{(x_+-x)(x-x_-)}}{2\pi\gamma x},
 \quad x_-<x<x_+,\label{eq:mp_density}\\
 x_\pm&=(1\pm\sqrt{\gamma})^2,\qquad
 \lambda_\pm=\frac{x_\pm}{m}.
 \label{eq:mp}
\end{align}
The density vanishes outside this interval. In the original
eigenvalue variable the corresponding large-dimension density
is $m\rho_{\mathrm{MP}}(m\lambda)$.

The two edges in Eq.~\eqref{eq:mp} illustrate two physical regimes.
When $\gamma\ll1$, the spectrum lies in a narrow interval around
$1/m$ with relative width $4\sqrt{\gamma}$. This is the near-maximal
mixing of Corollary~\ref{cor:nearmax}. At an equal bipartition
$\gamma=1$, the lower edge reaches zero and the rescaled Schmidt
coefficients $\sqrt{m\lambda_i}$ follow the quarter-circle law on
$[0,2]$. The broad spectrum gives a finite mean entropy deficit,
approaching $1/2$ nat by Eq.~\eqref{eq:pageformula}. Thus the same
finite-dimensional ensemble recurs at every depth, and the same
limiting spectral shape recurs whenever both dimensions are large
at the same aspect ratio.

\section{Discussion and Open Questions}\label{sec:discussion}

Conditional scale invariance is an exact property of Haar-random
pure states. Every conditional state is Haar-random at its own
dimension, and the entire family at a fixed depth is independent
of the outcome probabilities. The conditioning tree resolves one
wave function into independent leaf vectors and branching probabilities.
Page's formula describes the mean entanglement within a branch at
finite size, and the Marchenko--Pastur law describes the rescaled
spectrum in the large-dimension limit.

These results characterize the mathematical structure of the Haar
measure independently of any physical model. Possible applications include
the study of the Page curve, islands, and replica wormholes in black
hole evaporation~\cite{AlmheiriPage,AlmheiriReplica} and the recovery
of information in holographic quantum error correction~\cite{Petz,ChenPetz}.

We close with several open questions.
\begin{enumerate}
\item \textbf{Generalization beyond qubits.}
For a local Hilbert-space dimension $d$, a measurement of $B$ gives
$\ket{\psi_{A\mid b}}\sim\Haar(\mathbb C^{d^{|A|}})$, and the marginal
probabilities follow $\Dir(d^{|A|},\ldots,d^{|A|})$. Each node now
has $d$ children with Dirichlet-distributed branching probabilities.
Which properties survive for fermionic Gaussian or
symmetry-restricted random states? For
example, at fixed total particle number the number of particles
measured in $B$ determines the accessible sector of $A$.
\item \textbf{Approximate conditional scale invariance for $t$-designs.}
Theorem~\ref{thm:csi} is exact for Haar-random states. For an
$\epsilon$-approximate state $t$-design, such as those obtained
from suitable random circuits~\cite{BrandaoHarrowHorodecki},
conditioning involves division by $p(b)$. A small absolute error
can become a large relative error for a rare outcome. How do bounds
for a prescribed outcome compare with bounds averaged over outcomes
with their Born weights?
\item \textbf{Complexity of conditioning.}
For repeated preparations of a fixed input, postselecting a
prescribed $b$ takes $1/p(b)$ trials on average. For $K=2^\ell>1$ and $M=2^{n-\ell}>1$, Eq.~\eqref{eq:weights}
gives $p(b)\sim\mathrm{Beta}(M,(K-1)M)$ and hence
$\E[1/p(b)]=(MK-1)/(M-1)$. This cost grows as $2^\ell$, whereas
accepting any record takes a single trial. Which low-complexity
circuit ensembles exhibit approximate conditional scale invariance?
\item \textbf{Operational distinguishability.}
For $b\ne b'$ and $M\ge2$, the squared overlap
$F=|\braket{\psi_{A\mid b'}|\psi_{A\mid b}}|^2$ follows
$\mathrm{Beta}(1,M-1)$ by the argument leading to
Eq.~\eqref{eq:overlap}. With
$\rho_{A\mid b}=\ket{\psi_{A\mid b}}\bra{\psi_{A\mid b}}$,
the trace distance is
$T=\tfrac12\|\rho_{A\mid b}-\rho_{A\mid b'}\|_1=\sqrt{1-F}$.
Its mean is
\begin{align}
  \E[T] &=(M-1)\int_0^1 (1-F)^{M-3/2}\,dF \nonumber\\
        &=1-\frac{1}{2M-1}.
\label{eq:trace}
\end{align}
An observer who knows both states can distinguish them almost
perfectly at large $M$. For known reference states, classical
shadows can be used to estimate fidelities~\cite{HuangKuengPreskill}.
Given only the ensemble law, the observer
assigns $I_M/M$ to either branch. How much information about the
two states is needed to distinguish them in practice? A related
question in holographic error correction is how much of the boundary
suffices to recover bulk information~\cite{ChenPetz}.
\item \textbf{Continuous RG limit.}
As $n\to\infty$, the spacing $1/n$ in the conditioning fraction $\tau=\ell/n$ vanishes,
although each step still halves the Hilbert-space dimension.
Which observables admit a continuous limit under this scaling, and
does the fixed-point structure of Eq.~\eqref{eq:rgfixed} admit a
field-theoretic or conformal interpretation?
\end{enumerate}


\bibliography{Haar_CSI}

\end{document}